\documentclass[referee,a4paper,12pt,traditabstract]{swsc} 

\usepackage{graphicx}
\usepackage{txfonts}
\usepackage{subfigure}
\usepackage{epstopdf}
\usepackage[displaymath,mathlines]{lineno}
\usepackage[authoryear,round]{natbib}
\usepackage[backref]{hyperref}
\usepackage{url}

\hypersetup{colorlinks=true,citecolor=cyan,urlcolor=cyan,linkcolor=blue}

\begin{document}


   \title{How constant is solar radiation over the millennia }

   
   \titlerunning{How constant is solar radiation}

   \authorrunning{Zharkova and Vasilieva}



  \author{V. Zharkova
          \inst{1-3}
          \and
         I. Vasilieva\inst{2,4}
          }

   \institute{Northumbria University, Newcastle upon Tyne, NE1 8ST, UK; \\
              \email{\href{mailto: valja46@googlemail}{ valja46@gmail.com}}
              \and
              ZVS Research Enterprise Ltd. London, EC1V 2NX, UK 
              \and
              Space Research Institution, Kyiv, Ukraine 
           \and
            Main Astronomical Observatory, Golosiivo, Kyiv,  03127, Ukraine;\\
            \email{\href{mailto:vasil@mao.kiev.ua}{vasil@mao.kiev.ua}}
             }


 
  \abstract
   {In this study we continue the investigation of solar orbital motion effects on terrestrial environment  imposed solely  imposed by gravitation of large planets of the solar system, e.g. solar inertial motion. The total solar irradiance (TSI) produced by the Sun is calculated ffor every century from 2000 BC to 4000 AD years based on the official NASA ephemeris of the Sun-Earth distances of the selected years with a step of 100 years. The results are estimated for the annual (total  for a year) TSI for each year and for differences of the annual  TSI variations during the key phases of the solar and earth orbits when the sun is closest to earth. 
There are important features  derived from the total annual TSI variations during these millennia including: a) decline of the annual  TSI  variations from 2000 BC  to 4000 AD, similar to that reported by the temperature data served from the isotopes in the terrestrial biomass; b) indication to the annual TSI increases in 500-600 AD and 2800-2900 AD  comprising Hallstatt cycle pf 2300-2400 years; c) key periods of annual TSI oscillations derived with a wavelet analysis (225, 350-500, 1024 and 1985 years) are compatible with those derived from numerous observations; d) .close correlations (r=0.8) of the annual TSI variations  with the terrestrial temperature  variations during the Holocene from 2000 BC to 4000AD; e)  the temperature variations are found to lag the annual TSI variations by 2.5-3.0 years; f) centennial  differences in the annual TSI variations  for January-June and January-August of each selected year detect regular drops of the annual TSI in the every fourth century.  These drops resemble the occurrences of the grand solar minima in approximately 330-380 (350 in average) years derived with Principle Component Analysis from the eigen vectors of solar background magnetic field.  These newly discovered features  lend  a strong support  to the effects of the total solar irradiance defined by solar orbital motions on the terrestrial environment, in addition to solar activity considered, that requires urgent addressing in all terrestrial temperature models.}


   
   


   \maketitle

\section{Introduction}

Early research of the planetary gravitational feedback on the orbital motion of  Sun \citep{Jose1965, hays76} shown small planetary influences on the solar magnetism seen from the Earth, which  can have long-term effects on the Earth's climate.  As established by \citet{Jose1965, hays76, milankovich98} (see also \url{https://en.wikipedia.org/wiki/Milankovitch_-cycles}) there are various aspects of the Earth movements in the solar system, which can affect the terrestrial climate changes over many thousand years \citep{Jose1965, hays76, milankovich98}.  For example, the Earth axis tilt is shown to affect the terrestrial temperature variations with season and their durations, while the Earth orbit eccentricity and different type of precession define  long-term variations of the terrestrial temperature on a scale of 25, 40 and 100 thousand years as derived from the Antarctic glaciers \citep{rial03, akasofu10, abe13}. 

 \citet{Abreu2012} suggested that the tidal forces of large planets can excite gravity waves at the tachocline, which can propagate to the surface balanced by buoyancy of the solar interior \citep{Goldreich89, Barker10} and insert a net tidal torque in the small region between the tachocline and radiative zone. At the same time the shape of tachocline was inferred from helioseismic observations with prolate  geometry to show the ellipticity 1000 times higher than at the photospheric level \citep{Charbonneau1999}. 
 
These parameters, in turn, are likely to be the effective contributors governing the frequencies and  phases of the dynamo waves  in the outer layer, thus, producing  the resulting beating frequencies obtained from the summary wave caused by these two wave interference. \citet{Abreu2012} suggested that a possible planetary torque can appear from the non-spherical tachocline  and modulate the dynamo waves properties generated there \citep{Abreu2012}. The authors used either $^{10}Be$ or $^{14}C$ isotope production rates of the terrestrial proxies to derive the various periods of solar and terrestrial activity using wavelet analysis and found the periods close to 370 and 2200 years.

In the light of the recently reported double dynamo effects in the solar interior \citep{Zharkova2015} leading to occurrence of grand solar cycles and grand solar  minima between them, the planets of the solar system can surely perturb the properties of the solar interior governing the solar dynamo actions. Detection of two layers in the solar interior with different directions and speeds of meridional circulation where  two dynamo waves are generated from the solar background magnetic field  \citep{zharkova12, Zharkova2015} and the HMI helioseismic observations \citep{zhao2013} either by dipole \citep{Zharkova2015} or dipole plus quadruple \citep{popova18} magnetic sources  can lift these rather rigid requirements for the planetary torque to act very deeply inside the Sun at its tachocline. Instead, the planetary torque can affect differently the buoyancy and differential rotation of the convective zone in the  outer layers in both hemispheres, thus, producing there rather different $\alpha$- and $\Omega$-effects and different velocities of meridional circulation compared to those in the inner layer near the bottom of the tachocline. 

The study of solar eigen vectors in the past 120 thousand years \citep{Zharkova2019} \url{ https://www.nature.com/articles/s41598-019-45584-3} first detected the variations of baseline (zero-line) of solar magnetic field with a period of 2100 $\pm100$ years and linked it to the SIM.  From a description of Milankovich cycles the authors  assumed that the larger period (41K years)  of oscillations of the baseline shown in Fig.1 of the papers by \citet{Zharkova2019} is likely caused by the precession of the tilt of the axis of  Earth's  rotation relative to the fixed stars \citep{milankovich98}. \citet{Zharkova2019} also estimated the variations of resulting total solar irradiance (TSI) depending on the Sun-Earth distances, which raised a possibility of large TSI variations reaching Earth over millennia  as imposed by SIM similar to predictions by \citet{Abreu2012}. .Although, these estimations were severely criticised by the AGW supporters rejecting extra solar forcing that resulted in the paper retraction by the Editor of Scientific Reports on 4 March 2020.

However, later \citet{Zharkova2021} \url{ https://www.intechopen.com/chapters/75534}, using the official ephemeris of the Sun-Earth distances, reported by the official databases listed in section \ref{sec:ephem}, has proven  this assumption to be correct. TSI was shown to vary significantly over the 2200-2300 years in Hallstatt’s cycle \citep{Zharkova2023b} \url{ https://www.scirp.org/journal/paperinformation?paperid=124007}. The similar two-millennial TSI variations were proven from the observations of carbon 14 isotopes in the terrestrial biomass \citep{Reimer2009, Steinhilber2012, Vieira2011}.

These orbital oscillations of the Earth rotation about the Sun strongly affect the solar irradiance and temperature on the Earth. Solar irradiance is accepted to be one of the important factors defining  the temperature variations on the Earth and other planets as it is the main source of the energy. Reconstruction of the cycle-averaged solar total irradiance back to 1610 suggests that since the end of the Maunder minimum there was the increase of the irradiance by a value of about $1–1.5$ $Wm^{-2}$ \citep{krivova11}, or about 3$\%$ of the total solar irradiance. This increase is correlated rather closely with the oscillations of the baseline terrestrial temperature  \citep{akasofu10}, which is found to steadily increasing since the Maunder minimum (e.g. recovering from the mini ice age).  Although, it is not clear yet if this trend in the terrestrial temperature and solar irradiance is caused directly by the increased solar activity itself or by some other factors of the solar-terrestrial interaction in the  whole solar system and human activities. 

In the current paper presented at the fall AGU meeting 2026 we explore further  the official ephemeris of Sun-Earth distances presented in the NASA Horizon and Paris-Meudon Observatory websites and calculate the resulting TSI sent to Earth in 6000 years from 2000 BC to 4000 AD. with a step of 100 years. These TSI variations caused  by pure orbital motion of the Sun are also compared with the terrestrial temperature variations during Holocene using wavelet coherence analysis that allowed to discover important connections between these two entities.

\section{TSI results obtained from the official ephemeris of Sun-Earth distances} \label{sec_tsi_all}

\subsection{Solar orbital (inertial) motion} \label{sec:sim_data}
\subsubsection{General description} \label{sec:sim_gen}
 \citet{Jose1965, Kuklin1976} first suggested that solar activity on a longer timescale can be affected by the motion of  large planets of the solar system. This suggestion was later developed by many researchers \citep[see for example][]{Fairbridge1987, charvatova1988, Shirley1990, Palus2007}  who found that the Sun, as a central star of the solar system, is a subject to the solar inertial motion (SIM) around the barycenter of the solar system induced by the motions of the other planets (mostly large planets, e.g. Neptune, Jupiter, Saturn and Uranus). 
 
The SIM has very complex orbits induced the trifall positions of large planets achieved  for different planet configurations changing approximately within 370 years as indicated by \citet{charvatova1988}.The Sun rotates around the solar system barycentre inside the circle with a diameter of about $\Delta=4.3R_{Sun}$, or $\Delta$=$4.3\times 6.95\cdot10^5$ =$2.9885\cdot10^6$ km, where $R_{Sun}$ is a solar radius. This schematic drawing illustrates sudden shifts in the solar inertial motion (SIM) as the Sun travels in an epitrochiod-shaped orbit about the center-of-mass of the solar system. 

\begin{figure*}
\includegraphics[scale=0.38]{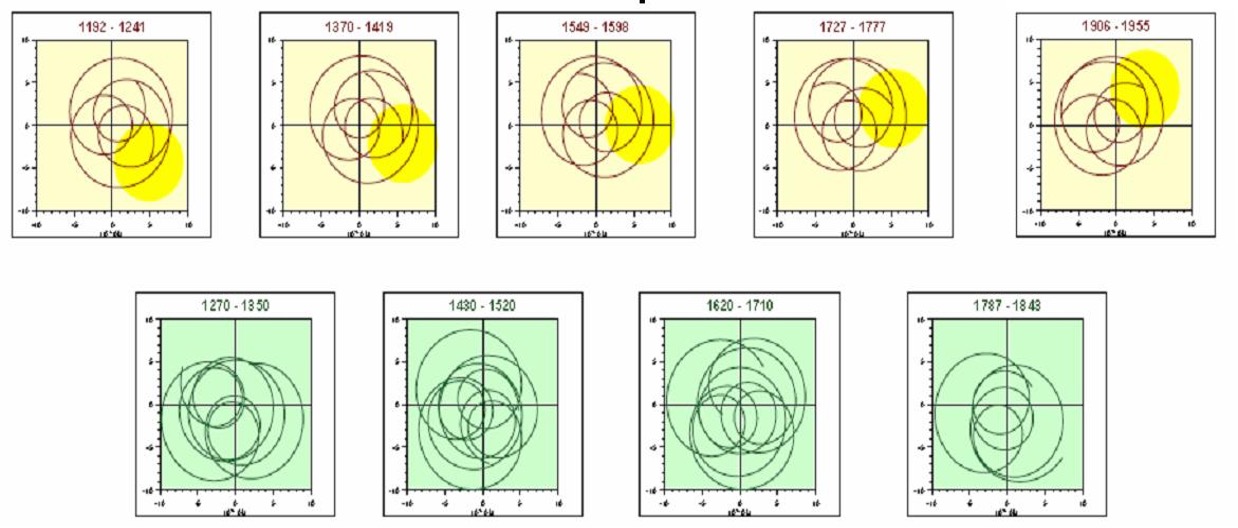}
\caption{Demonstration of a solar inertial motion imposed by the gravitation of large planets  dragging the Sun from the ellipse focus (barycentre) closer to some parts of the Earth orbit \citep{Palus2007}.} 
\label{fig:sim1}
\end{figure*}

It was also claimed that there is a a larger period of 2200-2400 years related to the full cycle of the planet positions in their rotation around the Sun \citep[see Fig. \ref{fig:sim1} from ][]{charvatova2000}.  In addition, the variations of the Sun-Earth distances during the millennia are affected by the gravitational effects of Jupiter, Saturn, Uranus and Neptune on the Sun’s inertial motion revealing the oscillations of the planet orbits with a period of 8.5 thousand years \citep{Perminov2018}.

\begin{figure*}
\includegraphics[scale=0.45]{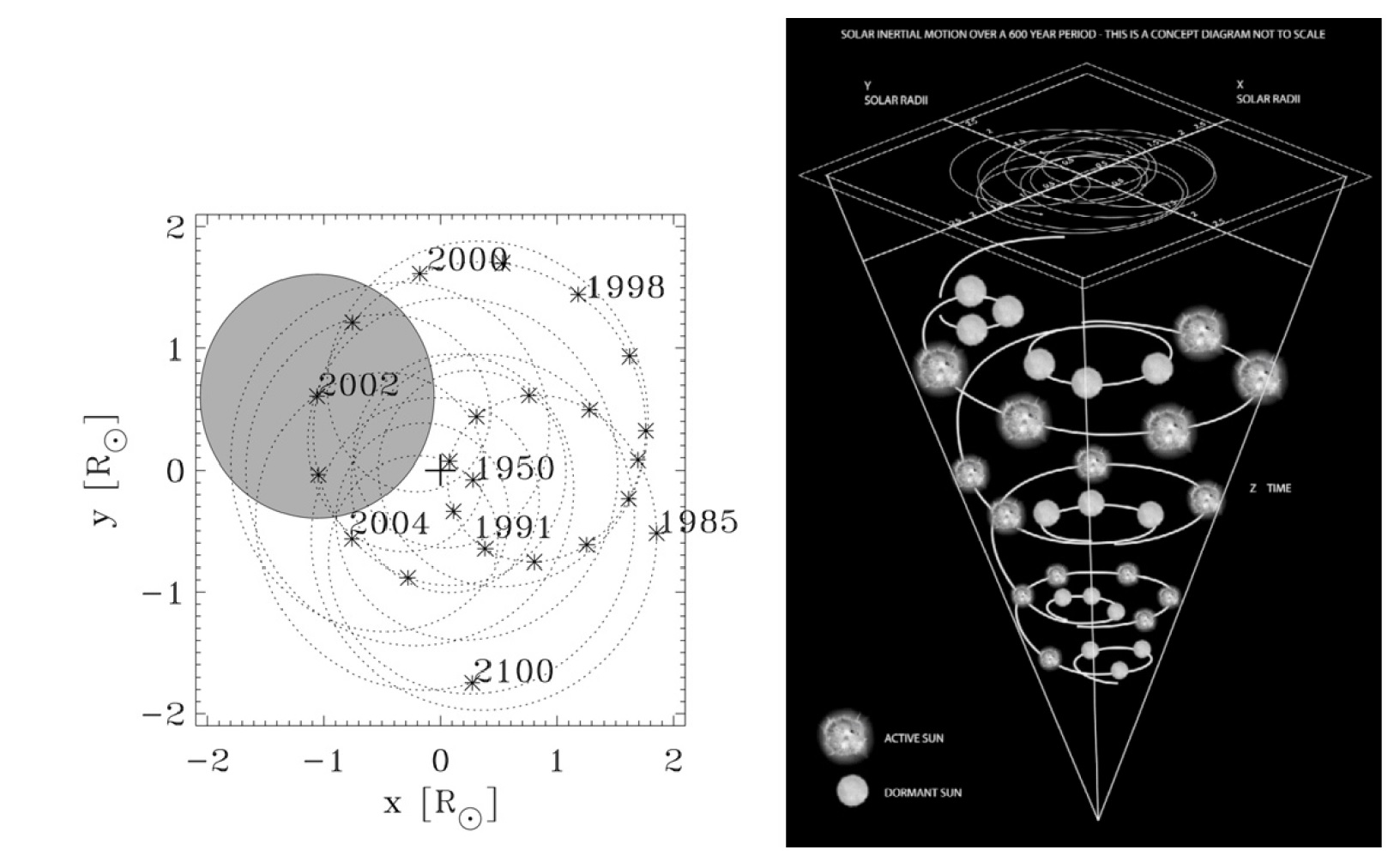}
\caption{Variations of a radius of solar inertial motion imposed by the gravitation of large planets  depending on the configuration of solar system planets at different times  \citep{mackey07}.} 
\label{fig:sim2}
\end{figure*}

The radii of the solar inertial motion (SIM) are constantly changing  depending on positions of the planets of the solar system with the total time span shown in Fig.\ref{fig:sim2} \citep{mackey07}. Therefore, Fig.\ref{fig:sim2} represents three complete179-year  solar cycles \citep{Fairbridge1987} lasting for about 600-700 years.  Each complete solar orbit consists of about eight, 22-year solar cycles \citep{mackey07}.  These motions of the Sun are affected by revolution of largest planets; Jupiter, Saturn, Neptune and Uranus, which have different periods of rotation about the barycentre of the solar system, thus, producing many combinations and periods or rotation about the barycentre hidden in the calculated official ephemeris of Sun-Earth distances  \citep{Folkner2014}.


\begin{figure*}
\includegraphics[scale=1.06]{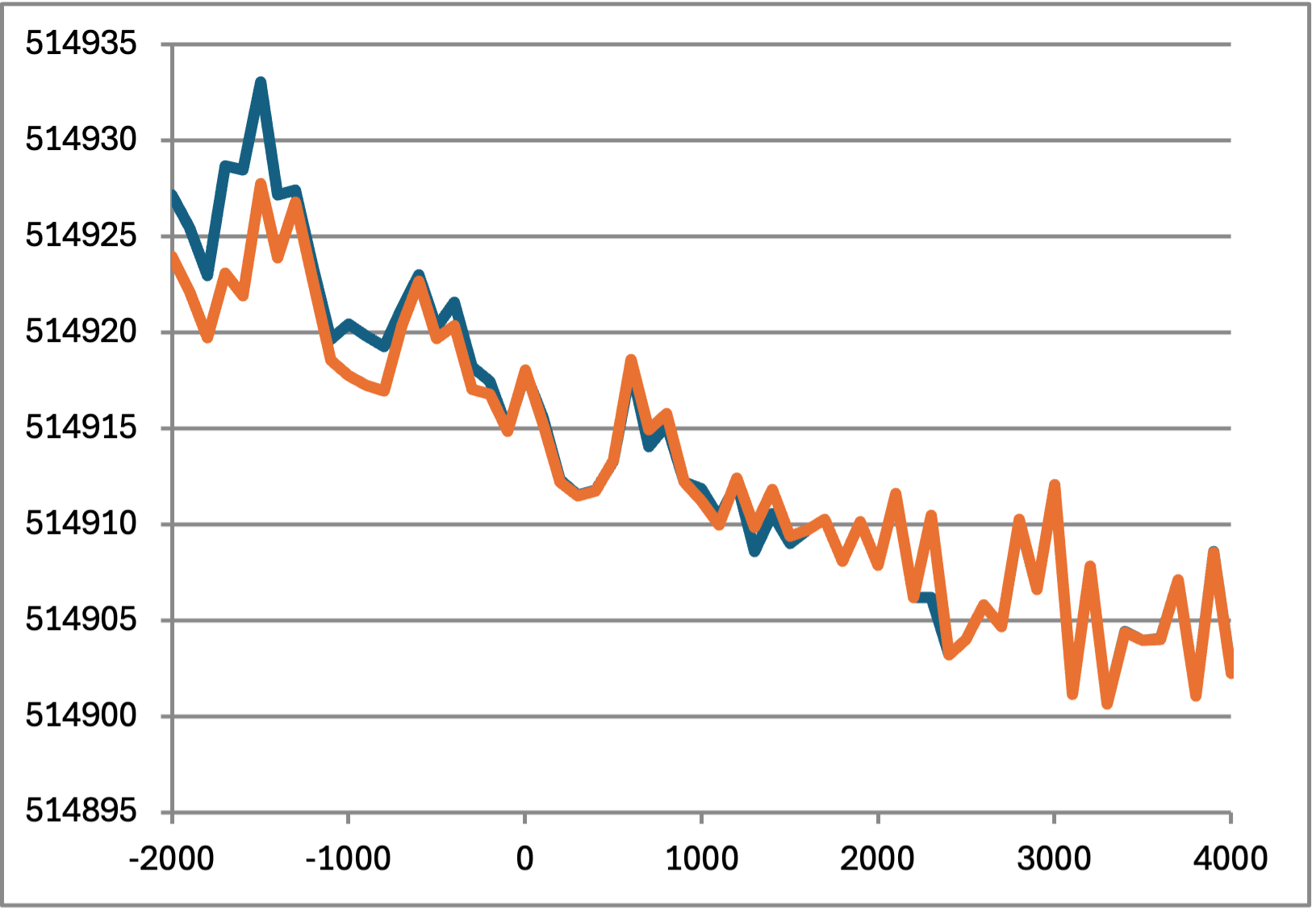}
\caption{ Annual TSI calculated from the two datasets: Horizon (blue) and PMO (red). For more details see section \ref{sec:ephem}.} 
\label{fig:tsi_db_comp}
\end{figure*}

\subsubsection{Official datasets for the ephemeris of Sun-Earth distances } \label{sec:ephem}
 In order to evaluate the effects of solar inertial motion imposed by gravitation of large planets we used the two official databases containing the official ephemeris of Sun-Earth  distances: NASA Horizon system and Paris-Meudon Observatory (PMO) VSOP87 database. 
 \begin{enumerate}
\item NASA Horizon system. The JPL Horizons on-line solar system data and ephemeris computation service \citep{Folkner2014} provides access to key solar system data and flexible production of highly accurate ephemerides for solar system objects  \url{https://ssd.jpl.nasa.gov/horizons/}.
\item Paris Meudon Observatory  VSOP87 dataset  'EARTH - Daily Heliocentric Distance and Light-Time Tables Based on the VSOP87 Theory  \citep{Laskar2011}, \url{https://neoprogrammics.com/vsop87/planetary_distance_tables/}
The demonstration of the Sun orbits about the barycentre of the solar system is described in section \ref{sec:sim_gen} and plotted in Figs.\ref{fig:sim1} and \ref{fig:sim2}. 

\end{enumerate}
\subsection{Daily and annual TSI calculations from the official NASA and PMO datasets} \label{sec:tsi_all}
\subsubsection{Calculation TSI with the inverse square method} \label{sec:inverse_sq}
These Sun-Earth distances were used to calculate the total solar irradiance  (TSI) sent by the Sun to Earth using the inverse squares method described by Zharkova, 2020,  Appendix 2 \url{https://solargsm.com/wp-content/uploads/2020/07/Appendix-2.pdf}.  The whole TSI data are normalised on the TSI  measured for 1 July 1700 as its magnitude was evaluated by many authors \citep[see for example][and references therein]{Lean1995}.
 
We calculated a sum of the annual TSI deposited  from the Sun to Earth in every chosen year for the period of -2000 BC to 4000 AD with a step of 100 years.  The annual TSI calculated from the two datasets: Horizon and PMO are compared in Fig.\ref{fig:tsi_db_comp}. 
 It can be seen that the both datasets are fairly compatible besides the early years of BD (2000-1000BC) where the Horizon dataset reveals slightly smaller S-E distances and, thus, slightly higher TSI sent to Earth and other planets. 
 
 Given large efforts in considering gravitation of all the celestial bodies  of the solar system in the Horizon database and much longer data duration, we use the Horizon system data for further research.

\begin{figure*}
\includegraphics[scale=0.25]{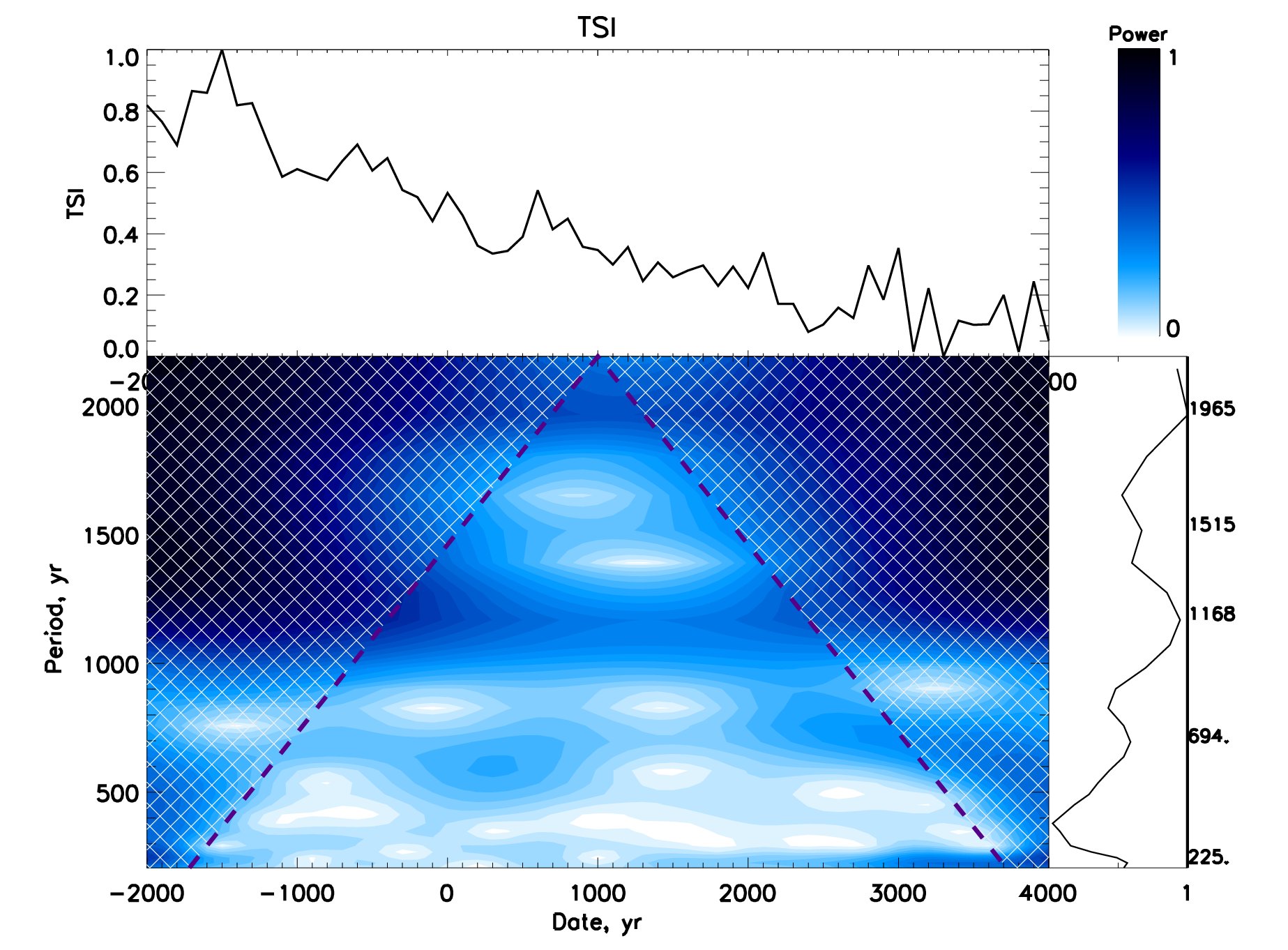} 
\caption{ Top plot: The annual TSI derived from the Sun-Earth distances in the period of 2000BC - 4000AD provided by the official ephemeris in the datasets of Horizon and PMO (see section \ref{sec:ephem} for details). } 
\label{fig:tsi_wl}
\end{figure*}
 
\subsubsection{Estimated variations of solar irradiance owing to SIM} \label{sim_est}
In 2000, 3 centuries after 1700, the Sun-Earth distance is reduced to $d_1=0.98630$ au, so the total solar irradiance at Earth  is $S_1\,=\, \frac{I_{\bigodot}} {(d_1)^2}=S_0\cdot\frac{d_0)^2}{(d_1)^2}$ , or $S_1\,= 1368 ~W/m^2$. Then in 2100, one century later, the S-E distance is to be reduced to $d_2\,=\,0.98603$ au, that  by substituting $d_1$ with $d_2$ will result in the increase of the solar irradiance at Earth to the magnitude of $S_2=1369 ~W/m^2$. And in 2700 the S-E distance is to be reduced to $d_3=0.98441$ au, so the TSI at Earth will increase to 1373 $W/m^2$.

With the current Sun-Earth distance  change taken from the the Horizon ephemeris the solar irradiance at Earth should be increased owing to the Sun moving closer to Earth in 2700 by  7$~W/m^2$ from the averaged magnitude after Maunder minimum (1366 $W/m^2$) that is 0.51$\%$ of the 1366 $W/m^2$ magnitude at MM. While by 2100 this increase should be reduced by factor 0.4 (400/1000) and for 2000 by factor 0.3 (300/1000), e.g. the increase of solar irradiance owing to the SIM will be 0.20$\%$, or 3 $W/m^2$ by 2100 and 0.15$\%$, or 2 $W/m^2$ by 2000.  Although, it was shown that if the motion equations of the effects of large planets on the Earth orbit are integrated directly as proposed by \citet{Laskar2011} then this S-E distance can further decrease up to a factor 1.5. This can lead to the further increase of solar irradiance over the 1000 years (from 1700 to 2700) by $0.77\%$, or 10.5 $W/m^2$  by 2700, to 0.31$\%$ , or 4.5 $W/m^2$  by 2100 and to 0.22$\%$, or 3 $W/m^2$  by 2000.

 Hence, the simulated increase of solar irradiance  since Maunder minimum caused by the S-E distance change derived from for the current Horizon ephemeris is expected at the magnitudes of (7.0-10.5) $W/m^2$ by 2700, and of (3.0-4.5) $W/m^3$ by 2100 or (2.0-3.0) $W/m^3$ by the present time (2000), where the first numbers refer to the distances taken from the JPL ephemeris by \citet{Folkner2014} and the second numbers refer to the distances calculated by the method of \citet{Laskar2011}. The irradiance increase of 2 $W/m^3$ is rather close to the magnitude of the TSI increase of 1.5 $W/m^2$  (from 1710 to the  2010) reported from the current SATIRE observations by \citet{krivova11}.
\subsection{Annual TSI variations} \label{sec:tsi_ann}
\subsubsection{Annual TSI variations  in 2000 BC-4000 AD} \label{sec:tsi6000}
In order to estimate accurately the total solar irradiance (TSI) variations in line with the variations of baseline magnetic field, we have looked at the calculations of the Earth heliocentric distance  ephemeris by \cite{Folkner2014} using the Horizon system In the period of 2000 BC - 4000 AD provided by the official ephemeris in the datasets of Horizon and PMO (see section 2 for details). 

These TSI results are based solely on the solar orbital motion taken from the official ephemeris of Sun-Earth distances discussed in section \ref{sec:ephem}. It appears that the TSI sent to Earth is highly affected not only by the solar activity of Sun but also by the gravitation of planets of solar system, which drag the Sun  from the barycentre into the positions closer to Earth orbit \citep[see Fig.8 and explanation in section 4 in ][]{Zharkova2023b}. As result of the SIM action on the solar orbital motion, the S-E distances change constantly that leads to continuous changes of the annual TSI sent to Earth in different periods in the past and future millennia.

Fig.\ref{fig:tsi_wl} (top plot) demonstrates the general trend in TSI variations during the last 2000 years of the Holocene and during the next 4000 years of AD while Fig.\ref{fig:tsi_wl} (bottom plot) shows wavelet spectrum of the TSI variations  over the 6 millennia (bottom left plot) with the global wavelet spectrum bottom right plot). It can be noted from Fig.\ref{fig:tsi_wl} (top plot) that there is a steady decrease of the annual Total Solar Irradiance (TSI) deposited to the planet Earth. This decrease is not gradual but has various periods of increases and decreases detected by wavelet analysis in Fig.\ref{fig:tsi_wl} (bottom plot)

In fact, the wavelet analysis of this annual TSI curve limited to 6000 years reveals the well-known variation periods of 225, 1168 and 1985 years, which were frequently reported from various observations of the Sun and Earth.  These period values should be considered as starting points given the short data duration of only 6000 years while the research is in progress to update this dataset to more millennia in BC. The TSI variations presented here are caused solely by the solar orbital motion. In order to get the overall picture, these  are to be combined with the relevant TSI variations caused by the solar activity itself that can account for a full range of the periods observed.

\subsubsection{Hallstatt's cycle in the annual TSI variations in 0-3000 AD} \label{sec:hallstatt}
\begin{figure*}
\includegraphics[scale=0.95]{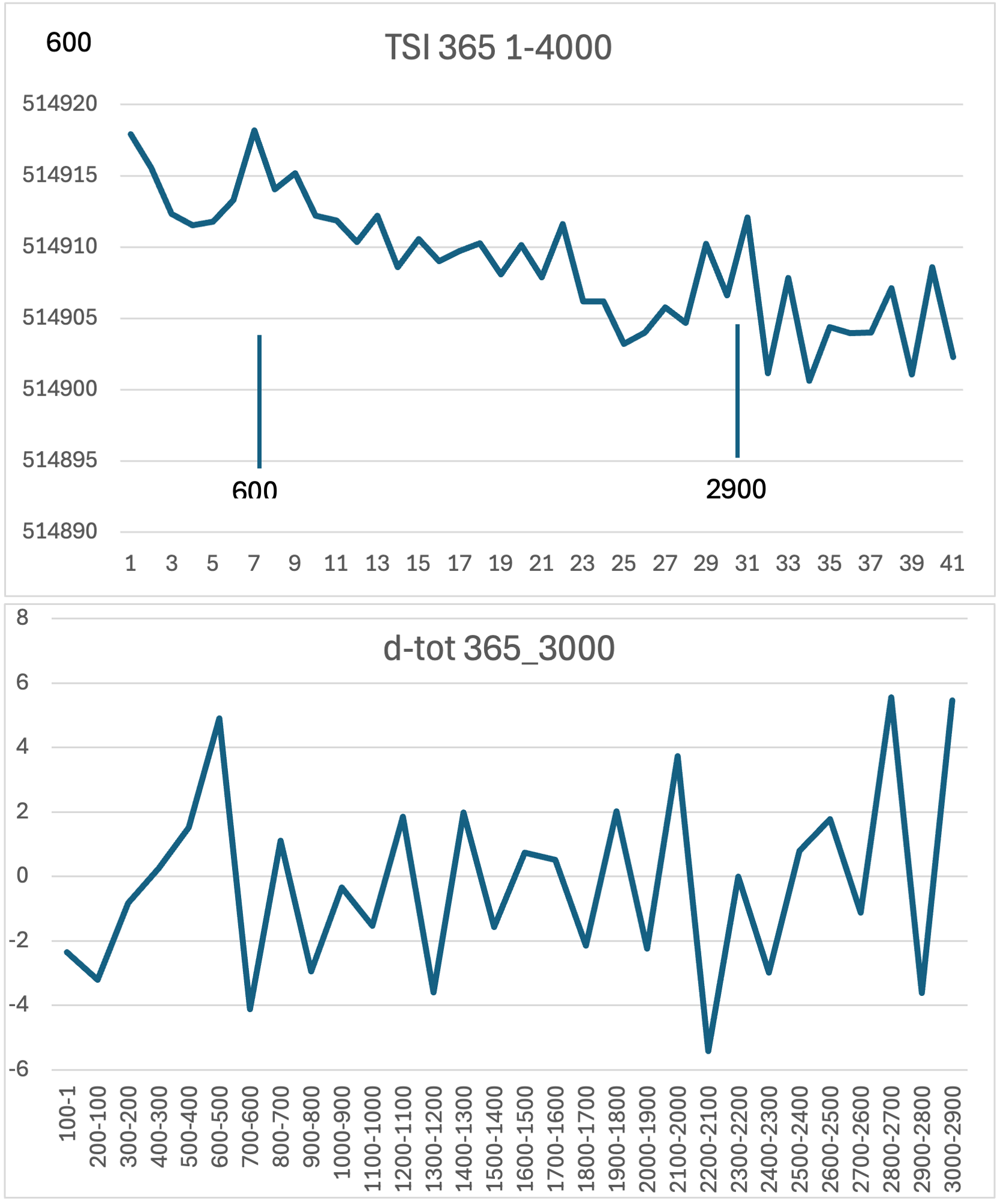}
\caption{ Close-up variations of the annual TSI ($W/m^2$) at the Earth heliocentric distance in the period of 0-4000 AD (top plot) and differences of the annual TSI ($W/m^2$) deposited in every century (bottom plot). The two vertical lines in the top plot indicate the maxima of Hallstatt's cycle of 2300 years from 500-600 AD to  2800-2900 AD when the TSI differences  in the bottom plot are maximal. The X-axis in the top plot gives a century factor , or a number of years if multiplied  by 100 years, e.g. 5 means 500 years, 21 means 2100 years and so on. } 
\label{fig:tsi_dif_3000}
\end{figure*}

 The close-up on the TSI variations in 0-4000 AD years shown in Fig.\ref{fig:tsi_dif_3000} clearly indicates a general reduction of TSI over 4000 years from zero AD combined with a few sharp decreases in the two specific periods of: 500-600 years and 2800-2900 years. These increases are marked by the vertical lines in the top plot and confirmed by the relevant peaks in the bottom plot.
 
These sharp peaks correspond to the Hallstatt's cycle of the TSI variations of 2300-2400 years derived previoiusly in anumber of observations \citep{Fairbridge1987, charvatova1988, charvatova2000, Reimer2009, Steinhilber2012, Vieira2011, Zharkova2023b}.
There are also smaller peaks of annual TSI sent to Earth  in the other years following the periods detected in section \ref{sec:tsi6000}. More of these periods are discussed in section \ref{sec:diff_tsi}.

\subsubsection{Differences in the annual TSI variations } \label{sec:diff_tsi}

\begin{figure*}
\includegraphics[scale=0.6]{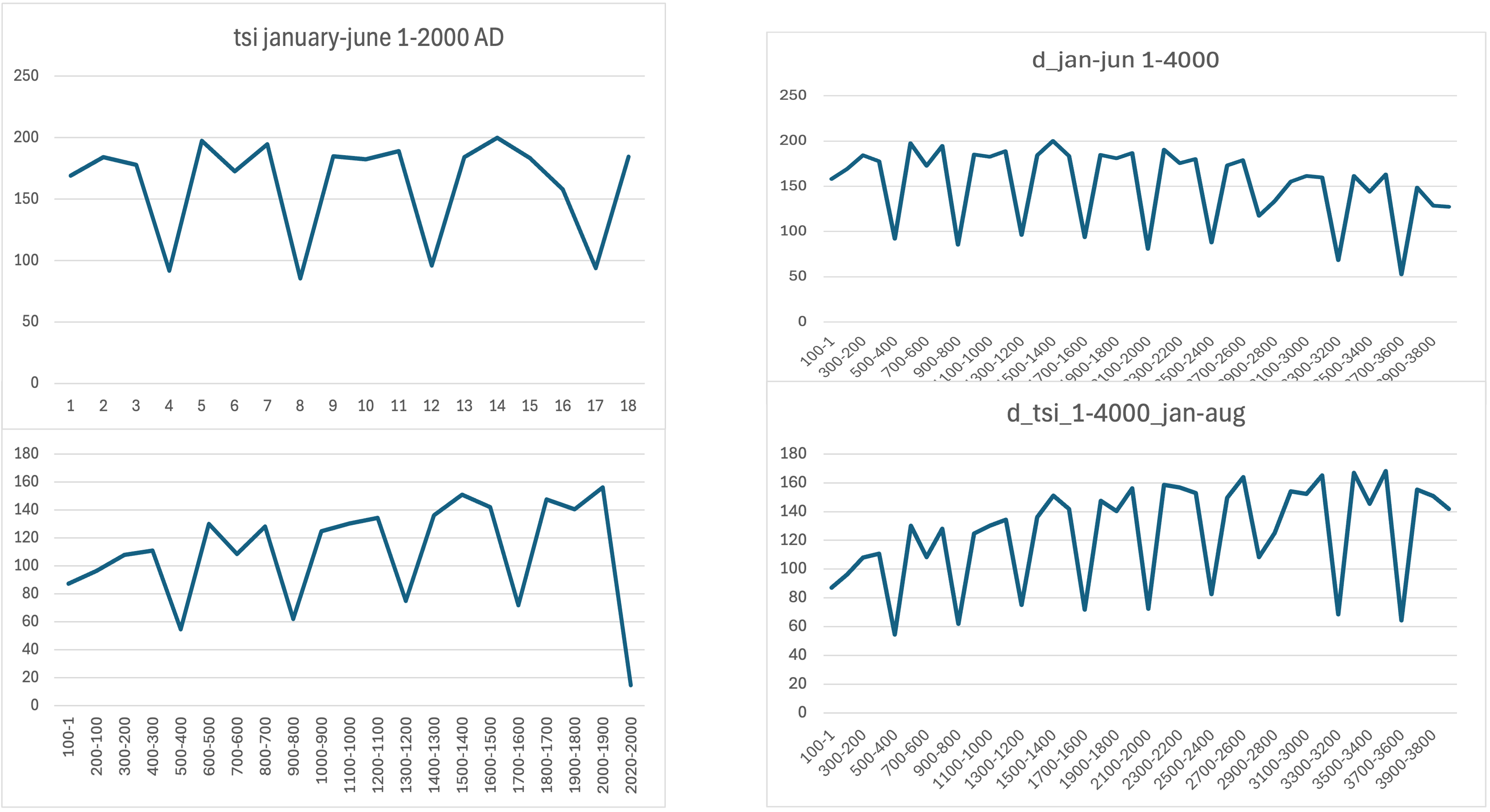} \\
\caption{ Variations of differences of the annual TSI (($W/m^2)$ in the periods of 0-2000 AD (left column) and 0-4000 AD (right column) for the January-June of a given year (top row) and January-August of given years (bottom row).  } 
\label{fig:dif_tsi_jan_aug}
\end{figure*}

A surprising outcome is revealed in the differences of the TSI deposited in different centuries showing  a saw-like variations in Fig.\ref{fig:dif_tsi_jan_aug}. In every 4-th century there are significant drops of TSI detected indicating grand solar minima reported from solar background magnetic field variations \citep[see Fig.3 in][]{Zharkova2015}  for a period of 1200-3200 AD or Fig.1 in \citet{Zharkova2018a} for a period of 1000 BC to 2000 AD.. 

The TSI sharp reductions occur in January-June in the period of 0-2000 from the nearly constant top TSI levels as seen in Fig.\ref{fig:dif_tsi_jan_aug}, top left. While in January-June in the period of 2000 - 4000 years the constant top level TSI is found decreasing as shown in Fig.\ref{fig:dif_tsi_jan_aug}, top right.
While the highest level of the difference annual TSI in January-August of a given century keeps increasing either in 0-2000 or in 0-4000 years as shown in Fig.\ref{fig:dif_tsi_jan_aug}, bottom left and right, respectively.

This saw-like variations of the TSI differences indicate that the planets are likely to somehow affect the action of solar dynamo as described by \citep{Abreu2012}  leading to the appearances of grand solar cycles and grand solar minima \citep{Zharkova2015,  Zharkova2023b}.
These plots can explain essential variations of terrestrial environments including temperature and El Nino/La Nina Southern Oscillations (ENSO) observed in the relevant periods that will be a scope of the forthcoming research.

\section{TSI variations and terrestrial temperature} \label{sec:tsi_temp}
In this study we explore the evident link between the annual TSi variations derived  solely from the orbital motion with the terrestrial temperature during the later Holocene period.
\subsection{Holocene temperature restoration} \label{sec:h_temp}

\begin{figure*}
\includegraphics[scale=0.5]{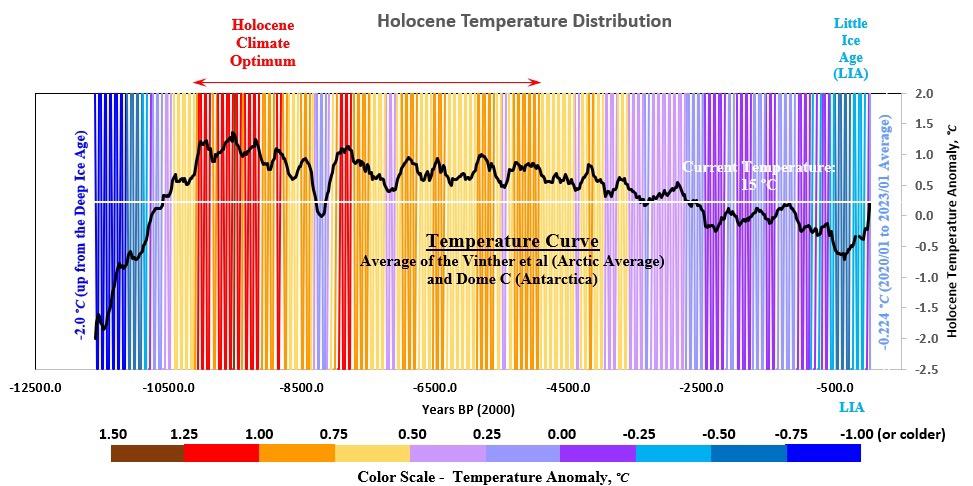}
  \caption{Terrestrial temperature variations during the Holocene  derived from \citet{Kaufman2023}. }
\label{fig:hol_temp}
\end{figure*}

A long-term perspective on global mean surface temperature (GMST), including warm periods during the history of the
Earth,  shown in Fig. \ref{fig:hol_temp} is needed to contextualise this multi-century global warming. In this sense natural variability in GMST during the Holocene may be seen as a baseline against which
the human influence on climate can be measured.  
.
Evidence for reconstructing and understanding GMST changes is more abundant for the Holocene, and especially the second half of the Holocene, than for any other multi-millennial period. A landmark reconstruction of GMST showed peak warmth during the mid-Holocene, when GMST reached about $0.8^\circ$ C higher than that of the preindustrial period.
 By contrast, early transient climate modelling showed that GMST was around -$0.5^\circ$ C colder during the mid-Holocene compared with preindustrial temperature, followed by continued warming.
 
This discrepancy between the late Holocene global cooling trend inferred from proxy evidence versus the warming trend simulated by climate models is known as the ‘Holocene temperature conundrum’ clearly seen in Fig.\ref{fig:hol_temp}. This contradiction has challenged both proxy-based palaeoclimate reconstructions and climate model simulations. In response, subsequent studies have attempted to resolve the conundrum by adjusting for possible weaknesses in the proxy data adding plausible forcing to climate models  or blending data and models all arriving at different conclusions about the cause of the conundrum and its solution \citep{Kaufman2023}. 

Let us consider a restoration of this Holocene temperature produced  in Fig.\ref{fig:hol_temp}  taken from \citep{Kaufman2023}.
Since there is no scientific consensus on how to reconstruct global temperature variations during the Holocene, the average shown here should be understood as only a rough, quasi-global approximation to the temperature history of the Holocene. 

We use this reconstructed temperature curve for the Holocene for a comparison with the annul TSI variations derived in section \ref{sec:tsi_ann} from the official NASA ephemeris of the heliocentric Sun-Earth distances.

\subsection{Comparison of the annual TSI and temperature  variations in the late Holocene } \label{sec:tsi_temp}
\begin{figure*}
\includegraphics[scale=0.23]{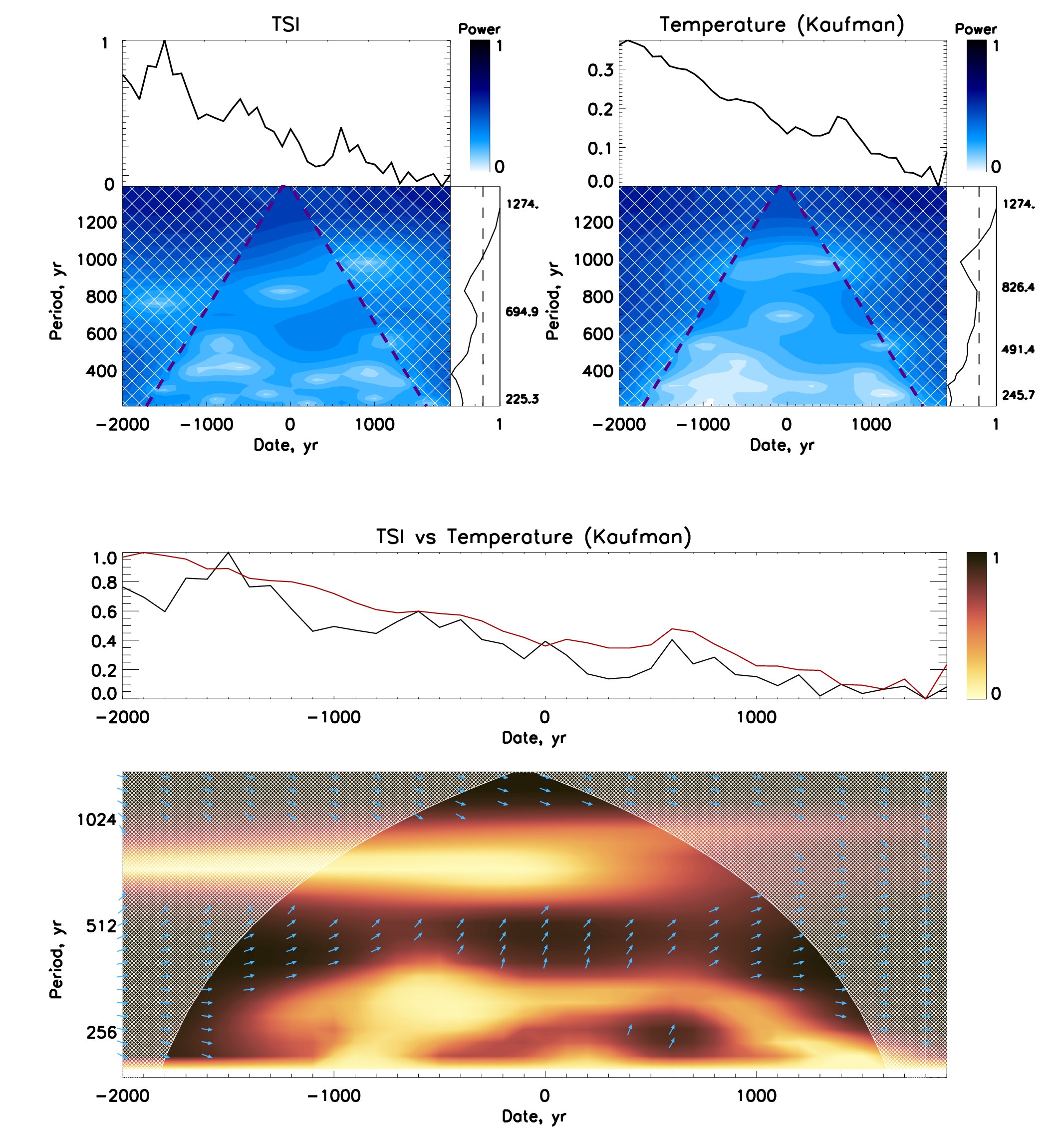} \\
\caption{Top plot: Wavelet analysis of the annual TSI deposition to Earth affected by S-E distances (left plot) and temperature variations  \citep{Kaufman2023} (right plot) in 6000 years. Bottom plot: Wavelet coherence analysis comparing the annual TSI and temperature variations. Dark parts show a correlation above 80\%. The arrows indicate that the temperature variations lag the annual TSI variations by 2.5-3 years.  } 
\label{fig:tsi_ktemp1_wl}
\end{figure*}

In Fig.\ref{fig:tsi_ktemp1_wl}, top plot, a wavelet analysis  is presented applied to  the annual TSI variations at Earth  in 2000 BC -4000 AD derived from the heliocentric S-E distances from section \ref{sec:ephem} (left plot) and reconstructed Holocene temperature variations  \citep{Kaufman2023} (right plot). In Fig.\ref{fig:tsi_ktemp1_wl}, bottom plot,  the wavelet coherence analysis of the Holocene temperature and the annual TSI variations  for  6000 years checking their correlation and possible time lag. 
 
The wavelet analysis of the annual TSI  and temperature variations  in 2000 BC - 4000 AD shown in the top plots reveal rather  similar periods: 225, 350-450, 1024  and 1985 years. This analysis could not show longer periods above 2000 years shown in section \ref{sec:hallstatt} because of the TSI data  limitation only  to 6000 years.  This point will be repaired in the research  in progress which extend the TSI data to a few further millennia backward (4000-8000 BC).

Surprisingly  a direct comparison of the annual TSI variations and terrestrial temperature  during late Holocene shown in Fig.\ref{fig:tsi_ktemp1_wl}, middle plot in the bottom image, reveals very close ($>$80\%) correlations of these datasets that lends a strong support to the temperature being a result of the solar influences (cooling, in this case). It means that the Sun in its SIM spends most time in the parts away from the barycentre where its heating is becoming restricted.

In addition, the wavelet coherence analysis (lower image, bottom plot) reveals a time lag of about 2.5-3 years for the temperature variations  following that of the annual TSI variations.  This indicates that the transfer of solar energy to the Earth is not direct to the surface but it is somehow stored inside, possibly by the ocean and is transferred later under the right conditions, which need to be investigated. One can assume that this time lag  of up to 3 years is likely to be linked to the effects of ONI/ENSO phenomena in the Pacific ocean and their transportation to the other latitudes of the Earth \citep{Zharkova2023a, Zharkova2024a}.
 
 \section{Conclusions}
In this research  we presented the investigation  on total solar irradiance (TSI) deposited to Earth during a few millennia of the late Holocene based solely on solar orbital (inertial) motions imposed by the gravitation of large planets of the solar system. The TSI produced daily by the sun  was calculated  for every century from 2000 BC to 4000 AD years based on the official NASA ephemeris of the Sun-Earth distances of the selected years with a step of 100 years. The TSI results affecting the Earth are estimated for the annual  TSI  (a sum of all days) for each year (1) and from  the differences of the annual  TSI variations between centuries during the different phases of the solar and earth orbits.. 

Important features are derived from the annual TSI variations during these six millennia that  can be summarised as follows:
\begin{enumerate}
\item During the late Holocene from 2000 BC  to 4000 AD there is a consistent decline of the annual TSI, similar to that reported by the terrestrial temperature  data restored from the isotopes in the terrestrial biomass.
\item There are detected increases of the annual TSI in 500-600 AD and in 2800-2900 AD indicating  to the TSI increases in 2300-2400 years comprising a  Hallstatt cycle.  
\item The wavelet analysis  of  annual TSI in 60000 years derived the periods  of 225, 350-500, 1024, 1985  years compatible with those derived from numerous solar and terrestrial observations. 
\item Using a wavelet coherence transform, the annual TSI variations from 2000 BC to 4000AD are  found to closely correlate (R=0.8) with the terrestrial temperature during the Holocene.
\item  At the same time the Holocene temperature variations are found to lag the annual TSI variations by 2.5-3.0 years meaning there are other processes (ENSO, volcanic activity etc) which transport this heating from the  oceans to the other parts of the planet.
\item The differences in the annual TSI variations derived  for January-June and January-August of each selected year  detect regular significant drops of the annual TSI in the every fourth century.  These drops resemble occurrences of the grand solar minima in approximately over 330-380 (350 in average) years derived with Principle Component Analysis from the eigen vectors of solar background magnetic field.  
\end{enumerate}
These newly discovered annual TSI variations and their links to the terrestrial temperature variations indicate a strong role of solar orbital motions in affecting terrestrial temperature and climate. Definitely, there is an urgent need to investigate the effects of the annual solar radiation sent the Earth on the terrestrial environment using not only solar activity and terrestrial atmospheric models but also  considering the important effects of solar orbital motion supplied by the official NASA ephemeris of Sun-Earth distances  on the solar forcing governing any changes in the terrestrial environment.



\section*{Acknowledgments}

\bibliography{swsc1.bib}
 

\end{document}